# Rotation-Curve-Based Rotational Energy Budgets and Radial Energy Distribution in Nearby Disk Galaxies

Saroj Khanal[1]*
[1]*Department of Physics, Amrit Science Campus, Tribhuvan University,
Kathmandu, 44200, Bagmati, Nepal.
Corresponding author(s). E-mail(s): hamiduimatra@gmail.com

Kiran Khanal[2]
[2]Department of Physics, Patan Campus, Tribhuvan University,
Kathmandu, 44200, Bagmati, Nepal.

Riju Bhattarai[3]
[3] Shreeyantra College , Tribhuvan University,
Kathmandu, 44200, Bagmati, Nepal.

Sanjay Kumar Sah[4]
[4]Department of Physics, Birendra Multiple Campus, Tribhuvan University,
Kathmandu, 44200, Bagmati, Nepal.

**Abstract**

We develop a rotation-curve-based framework to quantify the magnitude and radial organization of ordered rotational energy in nearby disk galaxies. Using the 175-galaxy SPARC sample, observed rotation curves are converted into effective spherical-equivalent enclosed dynamical-mass profiles and radial shell masses, from which the resolved rotational kinetic energy and its normalized radial distribution are derived. We introduce an entropy-like statistic, $H_E$, and its sampling-normalized form, $H_{rel} = H_E / \ln(N_points)$, to quantify the radial distribution of rotational energy. The derived rotational energies span more than seven orders of magnitude, from $2.37 \times 10^{46}$ to $2.65 \times 10^{53}$ J, with a median of $2.28 \times 10^{50}$ J. The median radius enclosing half of the resolved rotational energy is 0.565 $R_{max}$, while the median cumulative energy fractions within 0.25 $R_{max}$, 0.50 $R_{max}$, and 0.75 $R_{max}$ are 0.109, 0.402, and 0.746, respectively. The median $H_{rel}$ is 0.875. We further find an empirical scaling relation between rotational energy and resolved dynamical mass, $E_{rot} \propto M_{resolved}^{(1.634 \pm 0.012)}$ ($R^2 = 0.991$). These results demonstrate that observed rotation curves provide a reproducible basis for characterizing the resolved rotational-energy scale and distinguishing it from the radial organization of rotational energy.

## 1. Introduction

Rotation curves provide a spatially resolved probe of the dynamical structure of disk galaxies. In many spiral and irregular galaxies, the approximately flat outer rotation curves imply that the gravitational influence inferred from the observed circular motion extends well beyond the regions dominated by the visible stellar component [2, 8, 11]. Consequently, rotation-curve measurements have become fundamental to studies of galaxy dynamics, mass distributions, baryonic structure, and the empirical scaling relations connecting observable galaxy properties with their dynamical state. The Spitzer Photometry and Accurate Rotation Curves (SPARC) database provides a particularly suitable basis for such investigations by combining high-quality H I and Hα rotation curves with homogeneous 3.6-μm photometry for 175 nearby disk galaxies. The sample spans approximately five orders of magnitude in luminosity and four orders of magnitude in surface brightness, providing a broad dynamic range for population-level studies [5].

A substantial body of work has used SPARC to characterize the connection between baryonic structure and galaxy dynamics. Lelli et al. [5] constructed mass models for the 175 SPARC galaxies and quantified the relative contributions of stellar, gaseous, and dynamical components to the observed rotation curves. More recently, rotation-curve measurements have also been used to investigate the inner dark-matter halo structure of individual galaxies and its implications for bar dynamics, as demonstrated for DDO 168 by Khanal et al. [15]. Subsequent analyses demonstrated tight empirical relations between the acceleration inferred from rotation curves and that predicted from the observed baryonic distribution, as well as between stellar and dynamical surface densities [4, 7]. These studies illustrate the scientific value of retaining the radial information contained in rotation curves rather than reducing a galaxy to a single characteristic velocity [13]. Rotation curves have also played a central role in establishing empirical scaling relations such as the baryonic Tully–Fisher relation, which connects baryonic mass with characteristic rotational velocity across a wide range of disk galaxies [6].

Most such analyses, however, organize the information in rotation curves primarily in terms of velocity, acceleration, enclosed mass, surface density, or their scaling relations. An alternative description is possible by considering the ordered rotational motion from an energy perspective. Because the kinetic energy associated with circular motion scales as $V^2$, a spatially resolved rotation curve contains information that can be expressed not only as a velocity or dynamical-mass profile but also as a radial distribution of rotational kinetic energy. This does not introduce new information into the observations; rather, it provides a different physical representation of information already encoded in the rotation curve. Such a representation permits questions that are less naturally expressed in conventional velocity- or acceleration-based analyses: how much ordered rotational energy is associated with the resolved galaxy, where within the observed disk is that energy concentrated, and how does its radial organization vary across a heterogeneous galaxy population?

This energy-based perspective is particularly relevant for the SPARC sample because its galaxies span a wide range of dynamical masses, surface brightnesses, gas fractions, sizes, and rotation-curve shapes [5]. A common treatment of the radial rotation-curve information can therefore be used to separate two related but distinct aspects of galaxy dynamics: the overall magnitude of the resolved rotational-energy budget and the spatial organization of that energy. The former provides an integrated energetic scale, whereas the latter describes how broadly or narrowly the energy is distributed over the observed radial extent. This distinction is complementary to established galaxy scaling relations such as the baryonic Tully–Fisher relation and the radial acceleration relation; it does not seek to replace those relations, but instead asks whether an energy representation provides a useful additional diagnostic of resolved galaxy structure [6, 7].

An additional question concerns how rotational energy is distributed across radius, rather than simply how much rotational energy a galaxy contains. A galaxy in which the resolved rotational energy is concentrated within a relatively restricted radial region is energetically different from one in which comparable energy is distributed over a larger fraction of the observed disk. This motivates the use of an entropy-like statistic to characterize the radial organization of the derived rotational-energy distribution. In this study, the statistic is used strictly as an information-theoretic measure of the spread of the radial energy distribution, following the general concept of information entropy [9], and is not identified with the thermodynamic entropy of a galaxy. The effective number associated with this distribution also provides a useful interpretation of its spread in terms of the number of effectively contributing radial intervals [3, 14]. The distinction is important because rotation curves do not provide the complete thermodynamic state of a galaxy, and the present analysis does not assume thermodynamic equilibrium. Because galaxies in the SPARC sample contain different numbers of resolved radial measurements, the analysis also accounts for the dependence of the entropy measure on sampling resolution when comparing galaxies.

The objective of this study is to develop and apply a reproducible rotation-curve-based framework for quantifying both the magnitude and radial organization of ordered rotational kinetic energy in nearby disk galaxies. Using the 175-galaxy SPARC sample, we convert the observed rotation curves into effective enclosed dynamical-mass profiles and radial shell masses, from which we derive the rotational energy associated with successive radial intervals. These contributions are integrated to obtain a galaxy-scale rotational-energy estimate and normalized to construct a radial energy distribution. We then use $H_E$, its sampling-normalized form $H_{rel}$, and energy-enclosing radii to characterize the radial organization of the derived energy distributions across the sample. Their scaling with resolved dynamical mass and characteristic rotational velocity is subsequently examined.

The contribution of this study is methodological and diagnostic: it develops a systematic way to examine spatially resolved galaxy rotation curves through two complementary quantities; the integrated magnitude of ordered rotational kinetic energy and its radial organization. Applying this framework uniformly to the SPARC sample allows the overall energetic scale of a galaxy to be distinguished from how that energy is distributed across its observed disk. Based entirely on publicly available rotation-curve measurements, the approach is computationally straightforward and reproducible, requiring neither N-body simulations nor orbital integration. The following sections describe the SPARC data and the assumptions underlying the construction of effective mass and radial energy distributions, introduce the rotational-energy and entropy-like diagnostics, and examine their population-level scaling relations, physical interpretation, and limitations. Throughout, the analysis is restricted to rotation-curve-derived ordered rotational energy and is not intended to represent the complete mechanical or thermodynamic energy budget of a galaxy.

# 2. Theoretical Framework

## 2.1 Rotation-curve-based rotational energy

A measured galaxy rotation curve provides the circular velocity as a function of galactocentric radius. Under the approximation that the observed velocity represents ordered circular motion, a mass element (dM) at radius (R) contributes a rotational kinetic energy [1]:

$$dE_{rot} = \frac{1}{2} V^2(R) dM \tag{1}$$

Integrating over the resolved radial extent gives the rotation-curve-based rotational kinetic energy,

$$E_{rot} = \int \frac{1}{2} v^2(R). dM \tag{2}$$

which is evaluated numerically from the discrete radial measurements in the SPARC rotation curves. The corresponding enclosed dynamical-mass estimator and its uncertainty treatment are described in Section 3.

The resulting $E_{rot}$ represents the kinetic energy associated with ordered rotational motion traced by the observed rotation curve. It is therefore a resolved, rotation-curve-based diagnostic rather than the total mechanical or thermodynamic energy of a galaxy. In particular, the present framework does not include random stellar motions, gas thermal energy, magnetic energy, feedback-related energy, non-circular motions, or an independent reconstruction of gravitational potential energy. An important distinction is that the circular velocity inferred from a galaxy rotation curve reflects the gravitational potential generated by all contributing mass components, including stars, gas, and the dark-matter halo. These components need not share the same physical rotational motion. Rotation-curve decomposition studies explicitly distinguish the gravitational contributions of these components [13, 18], while dynamical analyses distinguish circular velocity from the actual azimuthal velocity of individual matter components (e.g., asymmetric-drift and pressure-support corrections). Accordingly, the mass-weighted energy calculated here is interpreted as an effective rotation-curve-derived energetic diagnostic under the adopted spherical-equivalent mass approximation, rather than as a direct measurement of the literal kinetic energy of all matter enclosed within each radius. This interpretation preserves the utility of the framework for comparing the integrated energetic scale and radial organization of observed rotation-curve profiles without requiring an assumption that all gravitating components participate in coherent disk rotation.

## 2.2 Radial energy distribution and entropy-like diagnostic

The integrated energy $E_{rot}$ provides an overall energetic scale but does not specify how that energy is distributed across the observed galaxy. Because the rotation curves are spatially resolved, the rotational-energy contribution can instead be evaluated over successive radial intervals. For the (i)-th interval, the corresponding energy contribution is denoted by $(\Delta E_i)$, and the normalized radial energy distribution is defined as

$$\frac{\Delta E_i}{E_{rot}}, \tag{3}$$

so that the resolved energy fractions satisfy ( $\sum_i p_i$=1).

This normalized representation separates the radial organization of rotational energy from its absolute magnitude. Cumulative energy fractions can consequently be used to define characteristic energy-enclosing radii, such as ($R_{50,E}$), the radius containing 50% of the resolved rotational energy. These quantities allow galaxies with different dynamical scales and physical sizes to be compared in terms of the relative radial organization of their rotational-energy distributions.

To provide a compact statistical description of this organization, we use the Shannon entropy of the normalized radial energy distribution [9],

$$H_E = -\sum_i p_i \ln p_i. \tag{4}$$

Here ($H_E$) measures the statistical spread of the rotation-curve-derived energy among the resolved radial intervals: more concentrated distributions have lower values, whereas more broadly distributed energy produces higher values. The associated effective number of contributing radial intervals is [3, 14]:

$$N_{\mathrm{eff}} = \exp(H_E) \tag{5}$$

Because the maximum possible value of ($H_E$) depends on the number of resolved radial measurements, comparisons among galaxies with different sampling densities require a sampling-aware normalization. We therefore define

$$H_{\mathrm{rel}} = \frac{H_E}{In\ N_{points}}. \tag{6}$$

where ($N_{points}$) is the number of available radial measurements. This quantity is used as a comparative, information-theoretic descriptor of the relative radial organization of the resolved rotational-energy distribution and is not interpreted as the thermodynamic entropy of a galaxy.

## 2.3 Characteristic energy scale and scope of the framework

In addition to the integrated rotational energy, a mass-normalized energetic scale can be defined as

$$\varepsilon_{rot} = \frac{E_{rot}}{M_{resolved}} = \frac{1}{2} V_{rms,rot}^2 \tag{7}$$

where ($M_{resolved}$) is the dynamical mass represented by the resolved rotation curve and ($V_{rms,rot}$) is the corresponding mass-weighted RMS rotational velocity. This representation separates the dependence of the integrated energy on the overall dynamical mass scale from the characteristic velocity scale of the resolved rotational state.

The framework is intended as an empirical description of the observed rotational state rather than a model of galaxy formation or evolution. The derived quantities depend on the observed radial coverage and on the assumptions used to convert the rotation curve into an effective enclosed dynamical-mass profile. Accordingly, $E_{rot}$, $R_{50,E}$, $H_E$, and ($H_{rel}$) should be interpreted as rotation-curve-based diagnostics of the resolved ordered rotational-energy budget.

The framework therefore provides two complementary levels of description: ($E_{rot}$) and its mass-normalized form characterize the overall energetic scale, while the normalized radial distribution, energy-enclosing radii, and entropy-like measures characterize how that energy is spatially organized across the observed galaxy.

# 3. Methodology

## 3.1 SPARC data and enclosed dynamical mass

We use the Spitzer Photometry and Accurate Rotation Curves (SPARC) database, which provides resolved rotation curves for 175 nearby disk galaxies together with 3.6-$\mu$m photometry and ancillary information [5]. For each galaxy, the primary observational inputs used in the present analysis are the galactocentric radius ($R_i$), observed rotation velocity ($V_{obs,i}$), and quoted velocity uncertainty ($\sigma_{v,i}$). The analysis is performed independently for each galaxy and uses the observed rotation curves directly, without numerical (N)-body simulations, orbital integration, or a galaxy-evolution model.

At each measured radius, an effective enclosed dynamical mass is estimated from the observed circular velocity as:

$$(R_i) = \frac{\text{R_i}\, V_{obs,i}^2}{G} \tag{8}$$

$$M_{(dyn)\ (<R_i)} = \frac{R_i V_{obs,i}^2}{G} \tag{9}$$

where (G) is the gravitational constant.

This relation follows from the circular-motion approximation [1]. This spherical-equivalent approximation is commonly used to derive dynamical mass profiles from galactic rotation curves [17, 18]. Because disk galaxies are flattened systems, the estimator is not interpreted as an exact reconstruction of their three-dimensional mass distribution. Instead, it provides a consistent rotation-curve-based effective mass profile over the observed radial domain. In the present analysis, ($M_{dyn}(< R)$ is interpreted as an effective spherical-equivalent enclosed dynamical-mass estimator rather than as a direct reconstruction of the true three-dimensional mass distribution of a disk galaxy. This provides a homogeneous conversion of the resolved rotation curves into a radial mass scale without requiring a separate decomposition into stellar, gaseous, and dark-matter components.

The resulting mass profile is used solely to construct the rotation-curve-based energetic diagnostics described below. Thus, the analysis does not attempt to determine the detailed physical origin of the gravitational potential.

## 3.2 Uncertainty propagation and monotonic mass reconstruction

Because the enclosed-mass estimator depends quadratically on the observed velocity, the quoted velocity uncertainty is propagated to the mass estimate using first-order error propagation:

$$2M_{dyn,i} \frac{\sigma_{v,i}}{V_{obs,i}} \tag{10}$$

The corresponding inverse-variance weights are defined as

$$\omega_i = \frac{1}{\sigma_{M,i}^2} \tag{11}$$

The raw estimator ($M_{dyn}(<R) = RV_{obs}^2/G$) can produce local decreases in the inferred enclosed mass when the observed rotation velocity declines between adjacent radial measurements. Such decreases are not physically admissible for an enclosed-mass profile, which must satisfy

$$M(< R_{i+1}) \geq M(< R_i)$$

Rather than deleting affected measurements or modifying the observed rotation curve, we impose this physical constraint on the derived mass profile using weighted isotonic regression [16]. The regression uses the inverse-variance weights ($w_i$) and determines the closest non-decreasing mass sequence to the raw estimates in the weighted least-squares sense.

The isotonic regression is applied uniformly to all galaxies in the sample, including galaxies whose raw mass profiles are already monotonic. This avoids introducing a selection-dependent correction rule. Importantly, the procedure is applied to the inferred enclosed-mass profile and not directly to the observed rotation velocities; the measured rotation curve is therefore retained as the observational input.

The effect of this constraint is evaluated through a sensitivity comparison between quantities calculated from the raw and isotonic mass profiles. The resulting differences in the derived rotational energy are reported separately as a robustness test.

## 3.3 Radial shell construction and rotational-energy diagnostics

After the monotonic mass profile has been constructed, radial mass increments are obtained from consecutive enclosed-mass estimates. For the innermost resolved contribution,

$$\Delta M_0 = M(< R_0) \tag{12}$$

with representative velocity

$$V_{0,rep} = V_{(obs)}(\mathrm{R}_0) \tag{13}$$

No unobserved rotation curve is extrapolated inward toward (R=0). Because the region interior to the innermost measured radius is not spatially resolved by the available rotation-curve data, its enclosed mass is treated as a single unresolved contribution and assigned the velocity measured at the innermost radius as its representative rotational velocity; this approximation does not imply a reconstruction of the internal radial energy distribution within that region.

For subsequent radial intervals, $\mathrm{M(R_{i+1})\text{-}M(<R_i)}$ , so that $\Delta M_i \geq 0$ by construction. Each increment represents the mass associated with a finite radial interval. Its representative radius is therefore defined at the interval midpoint,

$$\frac{R_i + R_{i+1}}{2} \tag{14}$$

The corresponding representative velocity is obtained by linear interpolation of the adjacent observed rotation-curve measurements, $V_{(obs)}(\mathrm{R_{i,mid}})$. This fixed midpoint convention avoids preferentially assigning a finite radial shell to either its inner or outer boundary and is applied consistently throughout the sample. The rotational kinetic energy associated with each radial contribution is then calculated as $\frac{1}{2} \Delta M_i V_{i,rep}^2$ and the total rotation-curve-based rotational energy is $\sum_i \Delta E_i$. This construction follows the established mass-weighted rotational-energy formalism used in galactic rotation-curve analyses, in which rotational energy is expressed as an integral of the squared rotational velocity over the differential mass distribution [19]. In the present work, this integral is evaluated numerically using the reconstructed mass increments and representative velocities of the radial shells. The shell-wise energy contributions therefore represent effective energetic weights constructed from the rotation-curve-derived mass increments and observed circular velocities; they should not be interpreted as component-resolved measurements of the actual kinetic energy of stars, gas, and dark matter.

The mass and velocity quantities are converted to SI units for the final energy calculation in joules. The resulting quantity represents the ordered rotational kinetic energy associated with the mass distribution inferred from the observed rotation curve over its measured radial extent. It is not interpreted as the total mechanical or thermodynamic energy of the galaxy and does not include stellar random motions, gas thermal energy, magnetic energy, feedback-related energy, or other non-rotational reservoirs. No extrapolation beyond the observed radial range is introduced.

For comparison among galaxies with different absolute energy scales, the radial contributions are normalized as

$$p_i = \frac{\Delta E_i}{E_{rot}}. \tag{15}$$

With $p_i \geq 0, \quad \sum_i p_i = 1$. The cumulative radial energy fraction is calculated as $\frac{\sum_{i \leq j} \Delta E_i}{E_{rot}}$ . Characteristic energy-enclosing radii, including ($R_{50,E}$), are obtained from this cumulative distribution. The radial energy distribution is additionally characterized using the information-theoretic entropy introduced in Section 2,

$$H_E = -\sum_i p_i \ln p_i$$

where terms with ($p_i=0$) contribute zero. The corresponding effective number of contributing radial intervals is $N_{eff} = \exp(H_E)$. Because ($H_E$) depends in part on the number of resolved radial measurements, the sampling-normalized quantity $\frac{H_E}{\ln(N_{points})}$ is used for cross-galaxy comparisons. These quantities are treated strictly as statistical descriptors of the radial organization of the derived rotational-energy distribution and not as thermodynamic entropy. A mass-normalized energetic scale is also calculated as $\frac{E_{rot}}{M_{resolved}}$ where $M_{resolved}$ is the outermost rotation-curve-based enclosed dynamical mass after application of the monotonicity constraint. Equivalently, $\frac{1}{2}V_{rms,rot}^2$, where ($V_{rms,rot}$) is the corresponding mass-weighted rms rotational velocity.

## 3.4 Sample-wide analysis, robustness, and methodological scope

The derived quantities are evaluated across the complete SPARC sample to investigate systematic relationships among the rotation-curve-based energetic properties and basic dynamical or structural characteristics [5]. The primary quantities considered are $E_{rot}$, $\varepsilon_{rot}$, $H_E$, $H_{rel}$, $N_{eff}$ , and the cumulative energy distribution $\left(F_{E(<R)}\right)$, together with characteristic rotation-curve and structural quantities available from the SPARC database.

Relationships among these quantities are assessed using appropriate correlation and scaling analyses. Where correlations are evaluated, statistical significance and scatter are reported in addition to visual trends. The analysis is observational and exploratory; empirical correlations are used to characterize systematic behavior within the sample rather than to infer a unique causal mechanism.

Several methodological checks are used to assess the robustness of the derived quantities. First, the occurrence and statistical significance of local decreases in the raw enclosed-mass estimator are evaluated using the propagated uncertainties. For adjacent points, the uncertainty of the raw mass difference is estimated as

$$\surd\left(\sigma_{M,i}^{2} + \sigma_{M,i+1}^{2}\right)$$

under the assumption of independent adjacent propagated uncertainties. Second, the rotational-energy calculation is repeated using both the raw and isotonic enclosed-mass profiles to quantify the sensitivity of ($E_{rot}$) to the monotonicity constraint. These diagnostics distinguish the physical requirement of a non-decreasing enclosed-mass profile from any substantive alteration of the resulting energetic scale. For the empirical scaling relations, ordinary least-squares linear regression was performed in logarithmic space, with both variables expressed as base-10 logarithms. The reported slopes and their standard errors were obtained from the fitted linear regressions, while the coefficient of determination $R^2$ was calculated as the square of the Pearson correlation coefficient in logarithmic space, which is equivalent to the coefficient of determination for simple ordinary least-squares regression with an intercept.

The methodology rests on several explicit assumptions. The observed rotation velocity is treated as tracing ordered circular motion; the conversion from velocity to enclosed mass uses the effective spherical-equivalent estimator described above; the enclosed mass is constrained to be non-decreasing with radius; and all energetic quantities are restricted to the radial range sampled by the observed rotation curve. Accordingly, the derived quantities describe the resolved rotational state represented by the observations rather than the complete energy budget, detailed mass decomposition, or evolutionary history of a galaxy. The framework is therefore intended as a homogeneous observational diagnostic that reorganizes information already contained in spatially resolved rotation curves into an integrated energetic scale and a radial description of its organization.

The complete galaxy-by-galaxy dataset containing the derived dynamical, rotational-energy, radial-distribution, information-theoretic, and numerical-validation quantities for all 175 SPARC galaxies is provided as Supplementary Table S1. The supplementary dataset enables independent inspection and reuse of the derived quantities reported in this study.

# 4. Results

## 4.1 Sample-wide rotation-curve and dynamical-mass characteristics

The 175 SPARC galaxies span a wide range of radial sampling, observed spatial extent, and resolved dynamical mass [5]. The distribution of maximum observed radius, $R_{max}$, is concentrated toward relatively small radii, although a smaller number of galaxies extend substantially farther (Figure 1a). All energetic quantities are therefore evaluated strictly within each galaxy's observed radial range, without extrapolation beyond $R_{max}$.

The monotonicity-constrained, rotation-curve-based dynamical masses span more than four orders of magnitude and exhibit an extended high-mass tail (Figure 1b). These values represent resolved enclosed dynamical masses rather than independently determined total galaxy masses. The substantial variation in dynamical scale and radial coverage motivates the use of normalized radial energy distributions and sampling-aware diagnostics alongside integrated energetic measures.

**Table 1. Summary statistics of the 175-galaxy SPARC sample used in the rotation-curve-based analysis.** The table gives the number of resolved radial measurements, maximum observed radius $R_{max}$, and resolved enclosed dynamical mass $M_{dyn}$, together with their minimum, 25th percentile, median, mean, 75th percentile, and maximum values. The dynamical mass corresponds to the outermost enclosed mass obtained from the monotonicity-constrained rotation-curve-based mass profiles described in Section 3.

| Quantity | Minimum | $25^{th}$ percentile | Median | Mean | $75^{th}$ percentile | Maximum |
| --- | --- | --- | --- | --- | --- | --- |
| Number of radial measurements | 4 | 9 | 14 | 19.38 | 25 | 115 |
| $R_{max}$ (kpc) | 0.71 | 6.56 | 11.27 | 18.68 | 25.33 | 108.31 |
| $M_{dyn}$ ($M_{\odot}$) | $1.24×10^{8}$ | $7.28×10^{9}$ | $2.78×10^{10}$ | $1.53×10^{11}$ | $1.63×10^{11}$ | $2.07×10^{12}$ |

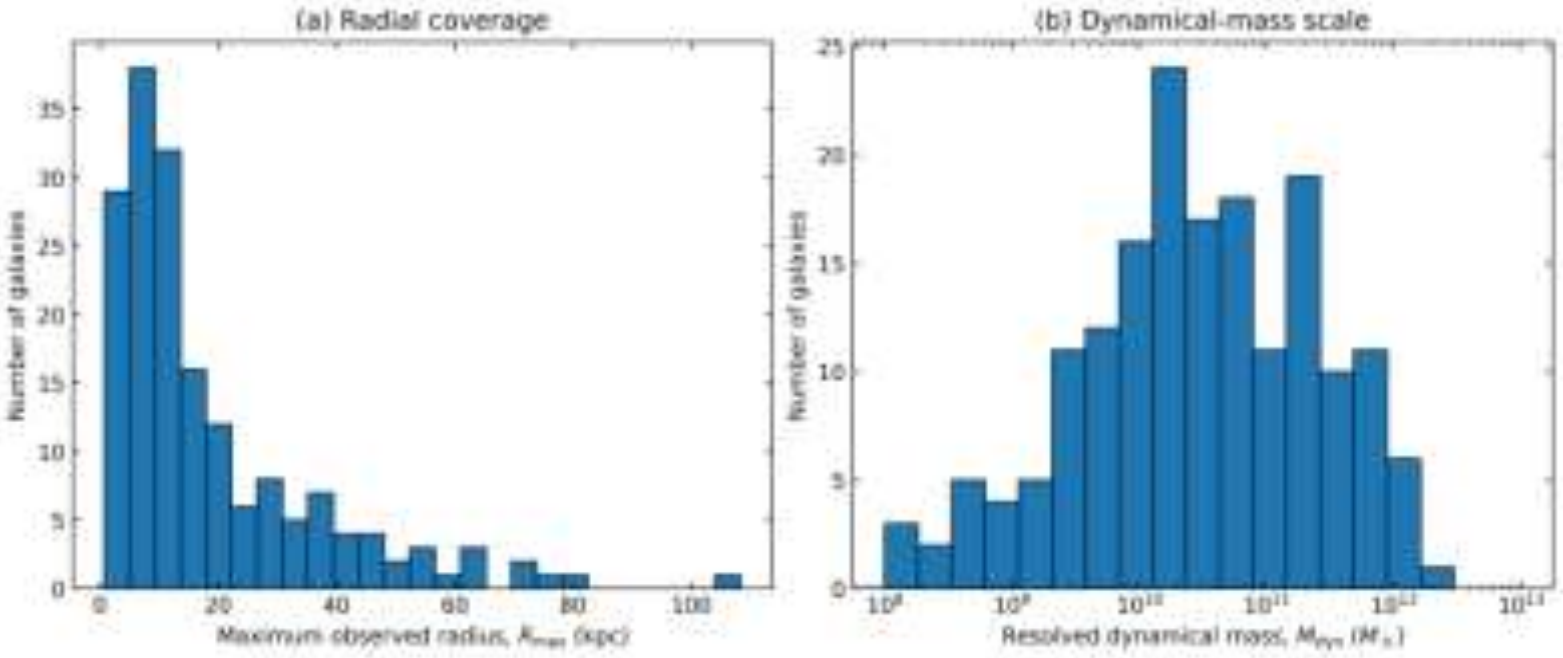

**Figure 1. Sample-wide radial coverage and resolved dynamical-mass distribution of the 175 SPARC galaxies.** (a) Distribution of the maximum observed radius, $R_{max}$, characterizing the radial extent of the available rotation curves. (b) Distribution of the resolved dynamical mass, ($M_{dyn}$), obtained from the rotation-curve-based enclosed-mass estimator after imposing the non-decreasing mass constraint described in Section 3. The mass distribution is shown using logarithmically spaced bins.

## 4.2 Rotation-curve-based rotational energy

The rotation-curve-based rotational energy was evaluated for all 175 SPARC galaxies using the shell-wise estimator defined in Section 3. This approach reorganizes the spatially resolved kinematic information provided by SPARC into an integrated measure of ordered rotational kinetic energy [5].

The resulting $E_{rot}$ distribution spans more than seven orders of magnitude, with a peak near $10^{50}$ J and an extended high-energy tail (Figure 2). The distribution reflects the substantial variation in dynamical scales represented across the sample; its numerical summary statistics are reported in Table 2.

Importantly, $E_{rot}$ represents the ordered rotational kinetic energy inferred from the observed rotation curves over their measured radial extent, rather than the total mechanical or thermodynamic energy of a galaxy. It excludes non-rotational energy reservoirs and does not constitute an independent estimate of the total gravitational binding energy.

**Table 2.** Summary statistics of the rotation-curve-based rotational energy for the 175-galaxy SPARC sample. The table gives the minimum, 25th percentile, median, mean, 75th percentile, and maximum values of $E_{rot}$ and its logarithmic representation, $\log_{10}(E_{rot}(J))$.

| Quantity | Minimum | 25$^{th}$ percentile | Median | Mean | 75$^{th}$ percentile | Maximum |
| --- | --- | --- | --- | --- | --- | --- |
| $E_{rot}(J)$ | $2.37×10^{46}$ | $2.53×10^{49}$ | $2.28×10^{50}$ | $8.91×10^{51}$ | $4.10×10^{51}$ | $2.65×10^{53}$ |
| $\log_{10}(E_{rot}(J))$ | 46.37 | 49.40 | 50.36 | 50.38 | 51.61 | 53.42 |

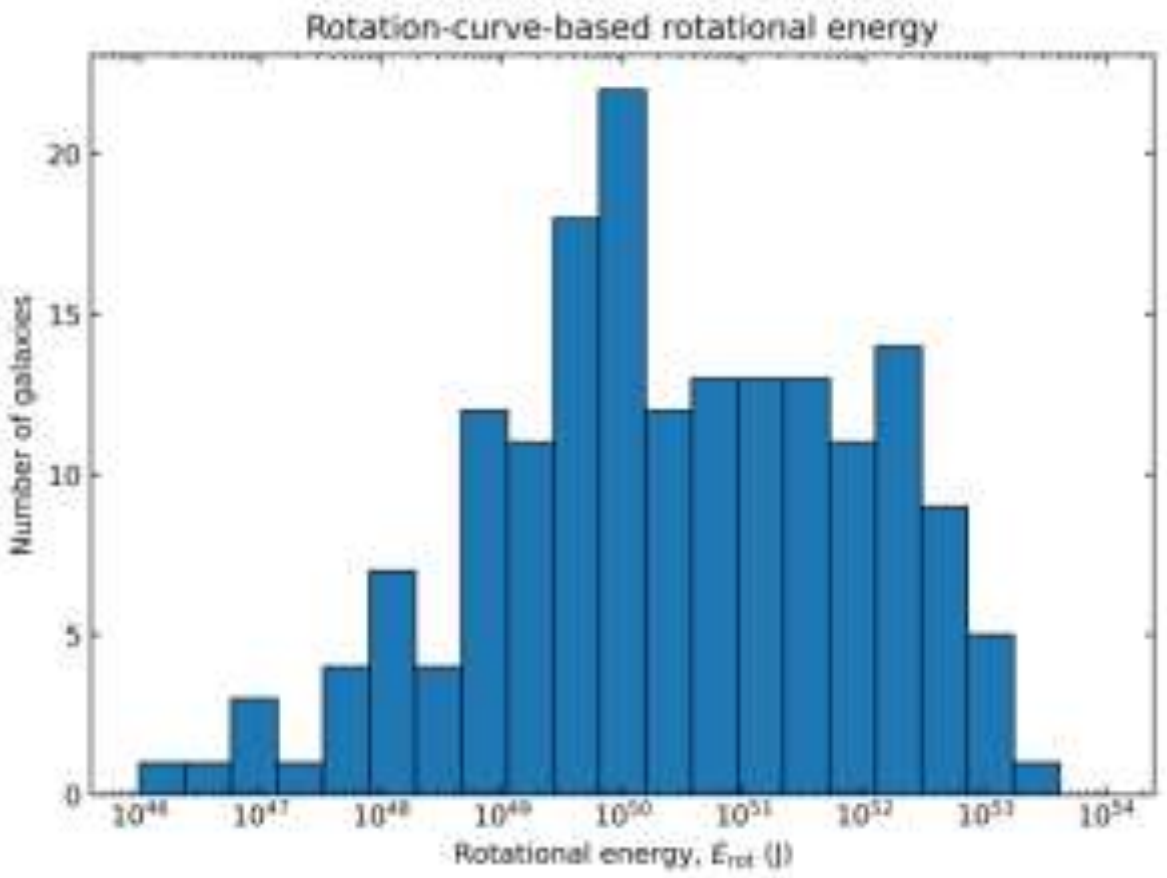

**Figure 2.** Distribution of rotation-curve-based rotational energy for the 175 SPARC galaxies. The rotational energy, ($E_{rot}$), is obtained by summing the shell-wise rotational kinetic-energy contributions derived from the rotation-curve-based enclosed dynamical-mass profiles. The horizontal axis uses a logarithmic scale. The distribution peaks near $10^{50}$ J and extends across more than seven orders of magnitude, with a pronounced high-energy tail.

## 4.3 Radial organization of rotational energy

The radial organization of rotation-curve-based rotational energy was characterized using the cumulative energy fraction,

$$F_E(<R) = \sum_{R_i \le R} p_i$$

where $p_i = \frac{\Delta E_i}{E_rot}$ is the fractional contribution of the (i)-th radial shell to the total resolved rotational energy. For each galaxy, the radii enclosing 25%, 50%, and 75% of the rotational energy were determined as $R_{25,E}$, $R_{50,E}$, and $R_{75,E}$, respectively.

Across the sample, the median normalized energy-enclosing radii indicate that 25%, 50%, and 75% of the resolved rotational energy are enclosed within approximately 37.54 %, 56.54 %, and 75.25 % of the maximum observed radius, respectively (Table 3). Normalization by $R_{max}$ facilitates comparisons of radial energy organization among galaxies with substantially different physical radial extents.

The median cumulative rotational-energy fractions within 0.25 $R_{max}$, 0.50 $R_{max}$, 0.75 $R_{max}$ are 0.1092, 0.4019, and 0.7464 respectively. The corresponding interquartile ranges are (0.0508–0.2343), (0.3081–0.5272), and (0.6815–0.8125). These distributions show that the fraction of rotational energy enclosed increases systematically with radius, while the interquartile ranges indicate substantial variation among galaxies.

The distribution of the normalized half-energy radius, ($R_{50,E}$ / $R_{max}$), is concentrated around its sample median, as shown in Figure 3a. This provides a population-level descriptor of radial energy organization that facilitates comparison despite the broad variation in physical half-energy radii across the sample. Together, the energy-enclosing radii and cumulative profiles characterize the spatial organization of the resolved rotational-energy distribution, complementing the integrated energetic estimates presented in Section 4.2.

**Table 3:** Summary statistics of characteristic radii describing the radial organization of rotation-curve-based rotational energy in the 175 SPARC galaxies. $R_{25,E}$, $R_{50,E}$, and $R_{75,E}$ denote the radii enclosing 25%, 50%, and 75% of the resolved rotational energy, respectively. The corresponding normalized quantities are expressed relative to the maximum observed radius, ($R_{max}$).

| Quantity | Minimum | $25^{th}$ percentile | Median | Mean | $75^{th}$ percentile | Maximum |
| --- | --- | --- | --- | --- | --- | --- |
| $R_{25,E}$(kpc) | 0.41 | 2.63 | 4.53 | 5.33 | 7.47 | 19.68 |
| $R_{50,E}$(kpc) | 0.47 | 3.81 | 6.74 | 9.01 | 11.67 | 41.55 |
| $R_{75,E}$(kpc) | 0.54 | 4.94 | 8.62 | 13.10 | 17.01 | 74.22 |
| $R_{25,E}$(kpc)/$R_{max}$ | 0.104 | 0.266 | 0.375 | 0.371 | 0.459 | 0.703 |
| $R_{50,E}$(kpc)/$R_{max}$ | 0.191 | 0.474 | 0.565 | 0.553 | 0.638 | 0.810 |
| $R_{75,E}$(kpc)/$R_{max}$ | 0.422 | 0.692 | 0.753 | 0.735 | 0.794 | 0.895 |

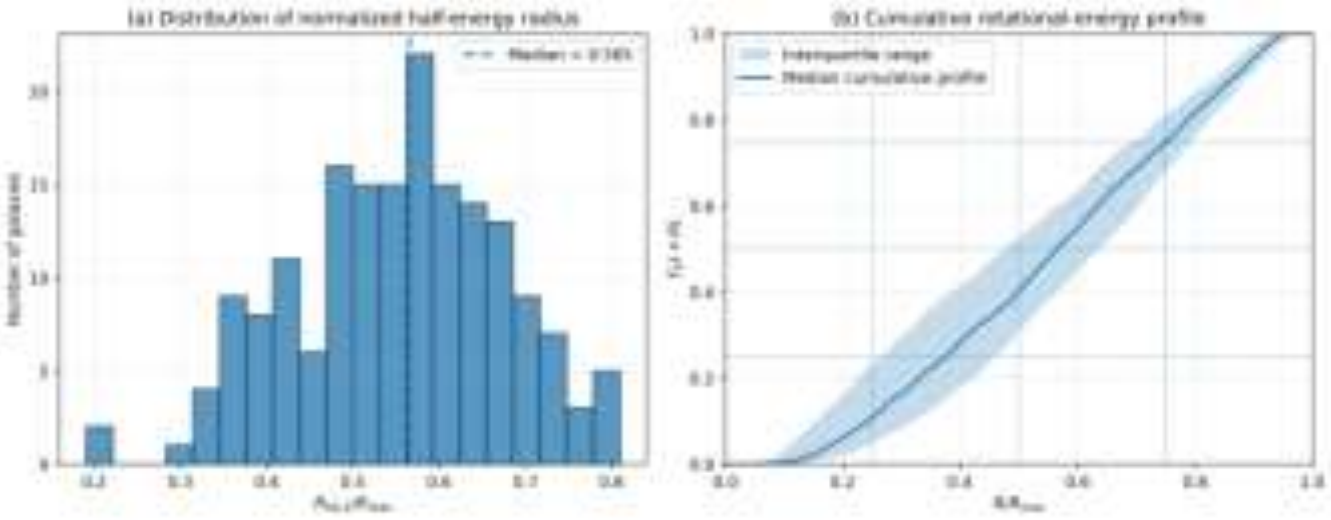

**Figure 3.** Radial organization of rotation-curve-based rotational energy across the 175 SPARC galaxies. (a) Distribution of the normalized half-energy radius, ($R_{50,E}/R_{max}$), where $R_{50,E}$ encloses 50% of the resolved rotational energy and ($R_{max}$) is the maximum observed radius. The dashed line marks the sample median. (b) Median cumulative rotational-energy fraction, ($F_E(<R)$), as a function of normalized radius ($R/R_{max}$). The shaded region denotes the interquartile range across the sample, and the markers indicate the median cumulative energy fractions at ($R/R_{max}$)=0.25, 0.50, and 0.75.

## 4.4 Entropy-like characterization of radial energy distribution

The radial distribution of rotation-curve-based rotational energy was characterized using the Shannon entropy of the normalized shell-energy distribution [9];

$$H_E = -\sum_i p_i \ln p_i.$$

where $p_i = \frac{\Delta E_i}{E_{rot}}$ is the fractional contribution of the $i^{th}$ radial shell to the total resolved rotational energy. This quantity measures how broadly the resolved rotational-energy budget is distributed among radial shells. Lower values of $H_E$ indicate greater concentration of energy in fewer shells, whereas larger values indicate a more broadly distributed energy budget. Here, $H_E$ is used strictly as an information-theoretic measure and is not interpreted as thermodynamic entropy.

The corresponding effective number of contributing shells is defined as $N_{eff} = \exp(H_E)$. Following the effective-number interpretation of Shannon entropy [9] $N_{eff}$ represents the number of equally weighted shells that would produce the same value of $H_E$. The sample-wide distributions of $H_E$ and $N_{eff}$ are summarized in Table 4. Together, these diagnostics characterize the degree to which the resolved rotational-energy distributions are concentrated among a limited number of shells or distributed across multiple radial shells.

The interpretation of $H_E$ and $N_{eff}$ must account for radial sampling. Because entropy is evaluated over the resolved shells, its value depends on both the physical energy distribution and the number and placement of radial measurements. These quantities are therefore treated as descriptive diagnostics of the resolved radial energy distribution rather than as sampling-independent intrinsic galaxy properties. They complement the energy-enclosing radii presented in Section 4.3: $R_{25,E}$, $R_{50,E}$, and $R_{75,E}$ describe where specified fractions of the total resolved energy are enclosed, whereas $H_E$ and $N_{eff}$ characterize how broadly that normalized energy is distributed among the resolved shells. As a numerical consistency check, the stored $N_{eff}$ values reproduce $\exp(H_E)$ for all 175 galaxies to the reported numerical precision.

Table 4 Summary statistics of the entropy-like characterization of the radial rotational-energy distribution for the 175 SPARC galaxies. $H_E$ denotes the Shannon entropy of the normalized shell-energy distribution, and $N_{eff} = \exp(H_E)$ denotes the corresponding effective number of contributing radial shells. The statistics describe the resolved radial energy distribution within the observed radial range.

| Quantity | Minimum | $25^{th}$ percentile | Median | Mean | $75^{th}$ percentile | Maximum |
|---|---|---|---|---|---|---|
| $H_E$ | 0.631 | 1.806 | 2.259 | 2.311 | 2.837 | 4.107 |
| $N_{eff}$ | 1.880 | 6.088 | 9.573 | 12.721 | 17.062 | 60.740 |

## 4.5 Sensitivity and robustness

The sensitivity of the derived rotational-energy estimates to the monotonicity constraint was assessed by comparing the raw rotation-curve-based enclosed-mass profiles with those obtained after weighted non-decreasing isotonic regression. Raw enclosed-mass profiles exhibited decreases in 45 of the 175 galaxies, corresponding to 93 decreasing adjacent intervals. The isotonic constraint removes these decreases and prevents non-physical negative shell masses. Its effect on the integrated rotational energy is small: the median relative change is 0%, the mean change is 0.157%, and the maximum absolute change is 5.161%, while the largest pointwise mass correction is 7.12%.

Numerical consistency was verified for the complete sample. All 175 galaxies have valid mass, energy, and entropy-like diagnostics, and the normalized shell-energy fractions satisfy $|\sum_i p_i - 1| \leq 3.33 \times 10^{-16}$. The independently calculated effective shell number also satisfies $N_{eff} = \exp(H_E)$ to the reported numerical precision for all galaxies. These checks indicate that the principal sample-wide results are not driven by substantial isotonic corrections or numerical normalization errors. The resulting diagnostics therefore provide a numerically consistent characterization of the resolved rotational-energy distribution, while $H_E$ and $N_{eff}$ remain dependent on the available radial sampling and are not interpreted as sampling-independent intrinsic galaxy properties.

**Table 5** Sensitivity and numerical validation of the rotation-curve-based energy and entropy-like calculations. The table summarizes the effect of the non-decreasing isotonic constraint on the derived rotational energy and the numerical consistency checks applied to the 175-galaxy sample. The isotonic correction produces only a small change in the integrated rotational-energy estimates, while the energy-fraction normalization and entropy relation are satisfied to numerical precision.

| Robustness/Validation Check | Result |
| --- | --- |
| Galaxies Analyzed | 175 |
| Galaxies with raw enclosed-mass decreases | 45 |
| Total decreasing adjacent intervals | 93 |
| Galaxies with negative raw shell masses | 45 |
| Median relative change in $E_{rot}$ after isotonic correction | 0.00 % |
| Mean relative change in $E_{rot}$ after isotonic correction | 0.157 % |
| Maximum deviation of $\sum_i p_i$ from 1 | $3.33 \times 10^{-16}$ |
| Mass-valid galaxies | 175/175 |
| Energy-valid galaxies | 175/175 |
| Entropy-valid galaxies | 175/175 |
| Maximum absolute relative change in $E_{rot}$ | 5.161 % |
| Maximum pointwise isotonic mass correction | 7.12% |

## 4.6 Sampling-aware energy organization and dynamical scaling

The distribution of rotational energy among radial shells is characterized using Shannon entropy and its normalized form, which expresses energy-distribution evenness relative to the available radial sampling [3, 9]. This normalization allows comparisons between galaxies with different numbers of observed rotation-curve measurements.

The analysis indicates that normalization substantially reduces the sampling dependence of the unnormalized entropy. After controlling for the global mass and energy scales, the residual association between Hrel and the number of radial measurements remains statistically non-significant ($\rho_S = -0.037$, $p = 0.628$). This supports the use of normalized entropy as a sampling-aware comparative descriptor, although complete independence from sampling cannot be assumed.

The partial-correlation analysis further indicates weak but statistically significant residual associations between normalized entropy and the global energy and mass measures. The association is positive for rotational energy ($\rho_S = 0.187$, $p = 0.013$) and negative for resolved dynamical mass ($\rho_S = -0.157$, $p = 0.039$), after controlling for the other global variable and radial sampling. These relationships suggest limited residual statistical structure in the radial energy distribution, but their modest strengths warrant a descriptive rather than causal interpretation [10]. The global scaling relations reveal strong associations between resolved mass, rotation-curve-derived energy, and characteristic rotational velocity. These relations are mathematically connected through the definition of rotational energy and therefore should not be interpreted as independent scaling laws. Their consistency instead provides an internal check on the derived quantities.

Overall, normalized shell-energy entropy provides a useful comparative descriptor of resolved rotational-energy organization across the SPARC sample. Together with the global scaling diagnostics, it offers a complementary characterization of galaxy rotation curves without implying a new dynamical law [5].

Table 6: Summary of normalized energy-entropy statistics, sampling dependence, and empirical scaling and correlation diagnostics for the 175 SPARC galaxies.

| Quantity/Diagnostic | Result | Interpretation |
| --- | --- | --- |
| $H_E$ vs $N_{points}$ | $\rho_s=0.928$, $p=5.39 \times 10^{-76}$ | Strong sampling dependence of unnormalized entropy |
| $H_{rel}$ vs $N_{points}$ | $\rho_s=0.136$, $p=0.073$ | Much weaker direct sampling dependence |
| $H_{rel}$ vs $N_{points}$, controlling for $\log_{10}(E_{rot})$ and $\log_{10}(M_{resolved})$ | $\rho_s=-0.037$, $p=0.628$ | No significant residual sampling association |
| $E_{rot}$ vs $M_{resolved}$<br><br>(OLS, log space) | slope =1.634 $\pm$0.012, $R^2$=0.991 | Strong empirical scaling relation |
| $V_{rms,rot}$ vs $M_{resolved}$, (OLS, log space) | slope =0.317 $\pm$0.006, $R^2$=0.946 | Strong empirical scaling relation |
| $H_{rel}$ vs $\log_{10} E_{rot}$, controlling for $\log_{10}(M_{resolved})$ and $\log_{10}(N_{points})$ | $\rho_s$=0.187, p=0.013 | Weak residual association |
| $H_{rel}$ vs $\log_{10} M_{resolved}$, controlling for $\log_{10}(E_{rot})$ and $\log_{10}(N_{points})$ | $\rho_s$=-0.157, p=0.039 | Weak residual association |
| $E_{rot}$ vs $M_{resolved,}$ spearman | $\rho_s$=0.995, p=$2.28 \times 10^{-176}$ | Very strong correlation between resolved mass and rotation-curve-derived energy |

Spearman coefficients are denoted by $\rho_S$. Partial-correlation coefficients are calculated while controlling for the two variables specified in each row. OLS slopes were fitted in base-10 logarithmic space; $R^2$ denotes the coefficient of determination

**Table 7. Sampling-aware energy organization, normalized entropy, and dynamical scaling diagnostics for the 175 SPARC galaxies. (Descriptive statistics)**

| Quantity | N | Minimum | 25th percentile | Median | Mean | 75th percentile | Maximum |
|---|---|---|---|---|---|---|---|
| $N_{points}$ | 175 | 4 | 9 | 14 | 19.38 | 25 | 115 |
| $H_{rel} = H_E/\ln N_{points}$ | 175 | 0.455 | 0.801 | 0.875 | 0.849 | 0.923 | 0.992 |
| $V_{rms,rot}(kmsec^{-1})$ | 175 | 13.83 | 56.64 | 87.98 | 115.26 | 172.59 | 358.42 |

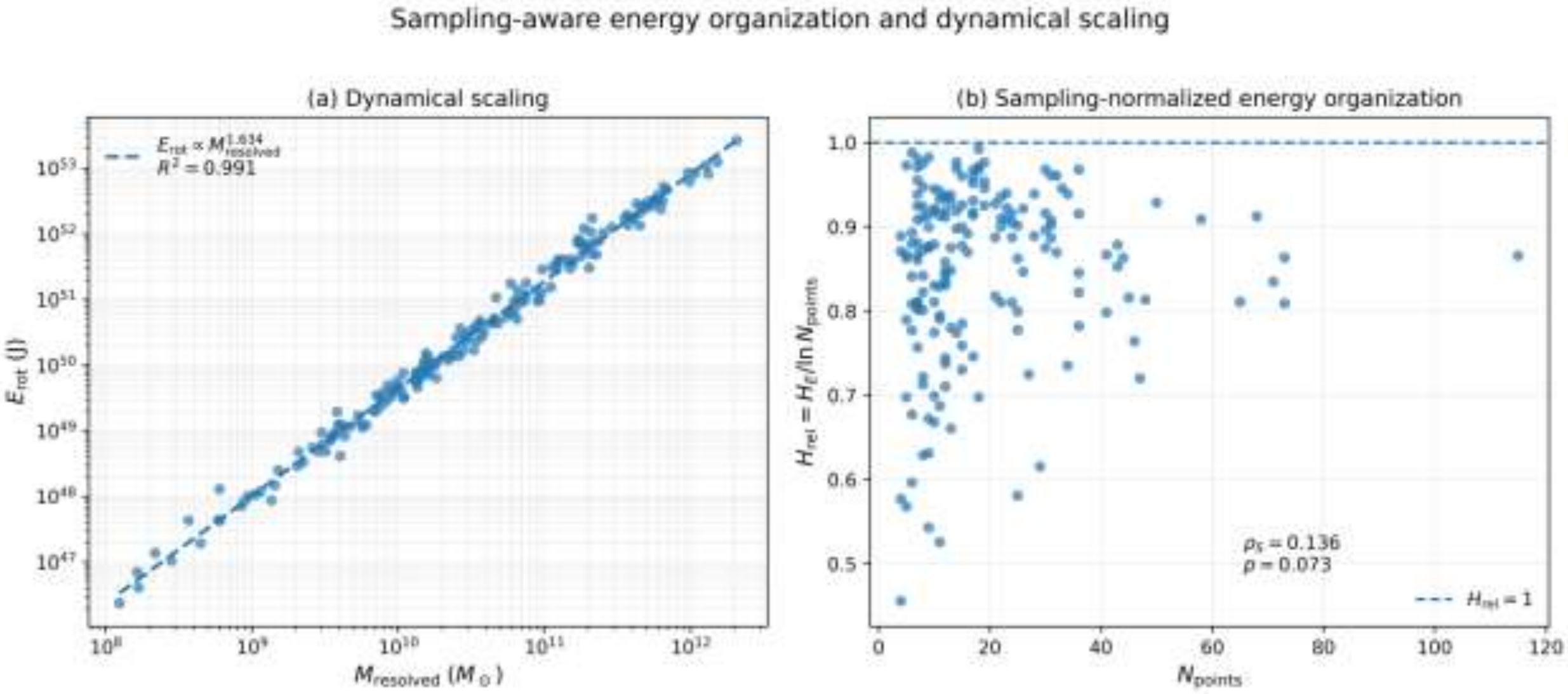

Sampling-aware energy organization and dynamical scaling across the 175 SPARC galaxies. (a) Rotation-curve-derived rotational energy ($E_{rot}$) as a function of resolved dynamical mass ($M_{resolved}$), shown on logarithmic axes. The dashed line represents the best-fitting power-law relation, $E_{rot} \propto M_{resolved}^{(1.634 \pm 0.012)}$, with $R^2 = 0.991$. (b) Sampling-normalized entropy measure ($H_{rel} = H_E / \ln N_points$) as a function of the number of radial measurements ($N_points$). The dashed horizontal line indicates the theoretical upper bound, $H_{rel} = 1$. The Spearman rank correlation ($\rho_S = 0.136$, $p = 0.073$) indicates a weak, statistically non-significant association between normalized entropy and the number of radial measurements.

### 4.6.1 Characteristic dynamical timescale at the half-energy radius

The characteristic orbital period at the half-energy radius, $R_{50,e}$, was estimated as $\tau_{50,e} = 2\pi R_{50,e}/V_{obs}(R_{50,e})$, using the observed rotation velocity obtained by interpolation within each SPARC rotation curve. This follows the standard circular-orbit definition of dynamical time [1]. All 175 half-energy radii lie within the observed radial coverage, avoiding extrapolation. The resulting timescales characterize orbital motion at the radius enclosing half of the derived energy budget; they should not be interpreted as dissipation or relaxation times. Their distribution is summarized in Table 8.

**Table 8. Descriptive statistics of specific rotation-curve-derived energy, RMS rotational velocity, and the half-energy orbital timescale for the 175 SPARC galaxies.**

| Quantity | N | Minimum | 25th percentile | Median | Mean | 75th percentile | Maximum |
|---|---|---|---|---|---|---|---|
| Specific rotation-curve-derived energy, $\varepsilon_rot$ ($km^2\ s^{-2}$) | 175 | 95.61 | 1,604.25 | 3,869.85 | 9,497.20 | 14,893.10 | 64,233.80 |
| Mass-weighted RMS rotational velocity, $V_rms,rot$ ($km\ s^{-1}$) | 175 | 13.83 | 56.64 | 87.98 | 115.26 | 172.59 | 358.42 |
| Half-energy orbital timescale, $\tau_{50,e}$ (Gyr) | 175 | 0.0665 | 0.3214 | 0.4223 | 0.4704 | 0.5741 | 1.4071 |

The specific rotation-curve-derived energy is $\varepsilon_{rot} = E_{rot} / M_{resolved} = ½V_{rms,rot}^2$, where E_rot is the rotation-curve-derived energy and $M_{resolved}$ is the corresponding resolved dynamical mass. The half-energy orbital timescale is $\tau_{50,e} = 2\pi R_{50,e} / V_{obs}(R_{50,e})$, converted to Gyr for R in kpc and V in km $s^{-1}$. The velocity at $R_{50,e}$ is interpolated within the observed SPARC rotation curve; all 175 half-energy radii lie within the observed radial ranges.

## 4.7 Discussion

This study establishes a rotation-curve-based framework for characterizing the magnitude and radial organization of ordered rotational energy in nearby disk galaxies. Applied uniformly to the 175 SPARC galaxies, the method converts observed rotation curves into effective enclosed dynamical-mass profiles and radial energy distributions. The resulting diagnostics distinguish the overall energetic scale from the spatial organization of the resolved rotational-energy budget, providing complementary descriptions of galactic rotational structure [5].

The derived rotational energies span more than seven orders of magnitude, demonstrating the applicability of the framework across substantially different dynamical scales. However, these energies represent rotation-curve-derived estimates associated with ordered circular motion, not the complete mechanical or thermodynamic energy of a galaxy. Furthermore, the enclosed-mass estimator assumes spherical equivalence and does not reconstruct the true three-dimensional mass distribution of flattened disk systems [1]. The resulting quantities should therefore be interpreted as comparative diagnostics within the adopted dynamical assumptions.

The radial analysis reveals substantial variation in the spatial distribution of resolved rotational energy. The median half-energy radius is approximately 56.5% of the maximum observed radius, while the median cumulative energy fractions within 25%, 50%, and 75% of that radius are approximately 10.9%, 40.2%, and 74.6%, respectively. These findings demonstrate that a substantial fraction of the derived energy budget extends beyond the inner observed regions. The variation in energy-enclosing radii and cumulative profiles further indicates that integrated rotational energy alone does not fully describe its radial organization.

The Shannon entropy of normalized shell-energy contributions provides a complementary statistical description of this organization [9]. Its exponential defines an effective number of contributing shells, consistent with the interpretation of effective diversity measures [3]. However, the strong dependence of unnormalized entropy on the number of radial measurements limits direct comparisons among differently sampled galaxies. Normalization by the logarithm of the number of measurements substantially weakens this dependence, supporting the use of normalized entropy as a sampling-aware descriptor. Nevertheless, the measure remains sensitive to observational coverage and radial discretization and should not be interpreted as thermodynamic entropy or an intrinsic, sampling-independent galaxy property.

The global scaling analysis demonstrates strong associations between resolved dynamical mass, rotation-curve-derived energy, and mass-weighted RMS rotational velocity. These relationships are mathematically connected through the definition of rotational kinetic energy and therefore do not constitute independent physical scaling laws. In contrast, normalized entropy exhibits only weak residual associations with energy and mass after accounting for sampling and the other global variable. Given the strong coupling between the derived mass and energy measures, these associations are best interpreted as exploratory statistical relationships rather than evidence of causal dependence or a universal energy–entropy law.

The robustness analysis indicates that the principal energy estimates are relatively insensitive to the imposed monotonic-mass reconstruction. Although local decreases occur in the raw enclosed-mass profiles, isotonic regularization produces small changes in the integrated energy estimates, and all galaxies satisfy the required numerical validity conditions. These findings support the internal consistency of the computational framework, although they do not replace full observational uncertainty propagation or eliminate systematic uncertainties associated with the adopted mass estimator.

Overall, the principal contribution is a reproducible, sample-wide characterization of rotation-curve-derived energetic scale and radial organization. The framework provides a basis for comparing galaxies through complementary integrated and dimensionless descriptors without introducing a new dynamical law. Establishing whether these quantities trace additional physical information about galaxy structure or evolution will require independent comparisons with morphology, baryonic mass distributions, surface brightness, gas content, and more detailed dynamical models.

## 4.8 Scope and limitations

The results of this study should be interpreted within the scope of the rotation-curve-based methodology and the radial coverage of the SPARC sample. The objective is to establish a consistent observational framework for characterizing the distribution of ordered rotational energy across the resolved radial extent of nearby disk galaxies. The derived quantities are not intended to represent complete galactic energy inventories or to replace detailed dynamical mass modelling.

First, the enclosed dynamical mass is estimated using the relation $M_{dyn}(<R) = RV_{obs}^2/G$. This provides an effective spherical-equivalent mass estimate under the assumption that the observed rotation approximately traces circular motion. Real disk galaxies are flattened systems in which stars, gas, and dark matter have different spatial distributions. Because the present analysis does not perform a component-separated baryonic and dark-matter decomposition, $M_{resolved}$ should be interpreted as a rotation-curve-derived dynamical quantity rather than a direct reconstruction of the true three-dimensional mass distribution.

Second, $E_{rot}$ represents the kinetic energy associated with ordered rotational motion traced by the observed rotation curves. It does not include random stellar motions, gas thermal energy, magnetic fields, feedback-related energy, or gravitational binding energy. Accordingly, the calculated quantity is a rotation-curve-based energetic diagnostic, not the total mechanical or thermodynamic energy of a galaxy.

Third, the radial energy distributions are restricted to the observed rotation-curve measurements. The analysis neither extrapolates the profiles inward to the galactic centre nor extends them beyond the maximum observed radius. Consequently, the derived quantities characterize only the resolved radial region of each galaxy. Differences in radial coverage and measurement density may influence the entropy-like statistic $H_E$. The normalized descriptor $H_{rel}$, defined by dividing $H_E$ by the natural logarithm of the number of radial measurements, reduces its direct dependence on sampling density but does not eliminate sensitivity to radial coverage or discretization. It should therefore be treated as a sampling-aware comparative measure rather than a fully sampling-independent intrinsic property.

Fourth, the monotonicity constraint applied to the enclosed dynamical-mass profiles is a regularization procedure intended to prevent decreases in the reconstructed cumulative mass. The robustness analysis indicates that this procedure has a limited effect on the integrated rotational-energy estimates: the median relative change is zero, the mean relative change is approximately 0.16%, and the maximum absolute relative change is approximately 5.16%. Nevertheless, isotonic reconstruction is a processing step applied to the rotation-curve-derived mass estimates, not an independent measurement of the underlying mass distribution. Its effect should therefore be understood in the context of the adopted estimator and weighting scheme.

Fifth, the analysis does not provide a complete propagation of observational uncertainties into the derived rotational-energy and information-theoretic quantities. Velocity uncertainties are incorporated into the mass estimates and used in the weighted isotonic reconstruction. The robustness analysis additionally evaluates the effect of the monotonicity constraint and checks the numerical consistency of the derived quantities. However, a more comprehensive uncertainty assessment would require accounting for correlated observational errors, distance and inclination uncertainties, and systematic uncertainties associated with interpreting observed rotation velocities as circular velocities. These contributions are not fully propagated in the present study.

Finally, the statistical relationships reported in Section 4.6 should be interpreted as empirical associations within the SPARC sample. The strong correlation between rotational energy and resolved dynamical mass indicates that the estimated energetic scale is closely connected to the overall dynamical scale traced by the rotation curves. The weaker residual associations involving normalized entropy do not establish causal relationships or a universal energy–entropy relation. Determining whether the radial organization of rotational energy is systematically associated with morphology, baryonic structure, surface brightness, gas fraction, or stellar population will require additional observational information and a dedicated comparative analysis.

Within these limitations, the contribution of this study is methodological and comparative. It provides a consistent procedure for converting resolved rotation curves into shell-wise rotational-energy distributions and characterizing those distributions through energy-enclosing radii and information-theoretic descriptors. Future extensions involving larger and more diverse galaxy samples, component-separated mass models, more comprehensive uncertainty propagation, and independent galaxy properties could establish whether these diagnostics contain information beyond that already encoded in the observed rotation curves.

# 5. Conclusion

This study develops and applies a rotation-curve-based framework for quantifying the magnitude and radial organization of ordered rotational energy in the 175-galaxy SPARC sample [5]. The method constructs effective spherical-equivalent enclosed dynamical-mass profiles, applies non-decreasing mass reconstruction, and derives shell-wise rotational-energy distributions across the observed radial extent of each galaxy.

The derived rotational energies span more than seven orders of magnitude, from $2.37 \times 10^{46}$ to $2.65 \times 10^{53}$ J, with a median of $2.28 \times 10^{50}$ J. The median half-energy radius is 0.565 times the maximum observed radius, while the median cumulative energy fractions within 0.25, 0.50, and 0.75 of that radius are 0.109, 0.402, and 0.746, respectively. These results demonstrate substantial variation in the radial distribution of resolved rotational energy.

The information-theoretic analysis, based on Shannon entropy [9], yields a median entropy of 2.259 and an effective number of contributing shells of 9.57. The normalized descriptor has a median of 0.875 and a weak, statistically non-significant correlation with the number of radial measurements (Spearman's $\rho = 0.136$, $p = 0.073$). This provides a sampling-aware comparative measure of radial energy organization, rather than a thermodynamic or fully sampling-independent property.

The rotational-energy–mass relation has an exponent of $1.634 \pm 0.012$ ($R^2 = 0.991$), while the corresponding mass-weighted RMS rotational velocity scales with resolved mass with an exponent of $0.317 \pm 0.006$ ($R^2 = 0.946$). Their consistency reflects the defining relationship between rotational energy, mass, and RMS velocity rather than two independent scaling laws.

The robustness analysis shows that monotonic mass reconstruction produces a median relative energy change of zero, a mean change of approximately 0.16%, and a maximum absolute change of 5.16%. All 175 galaxies pass the numerical validity checks. These results support the internal consistency of the adopted computational procedure.

Overall, this work provides a reproducible framework for characterizing resolved rotational-energy distributions through energy-enclosing radii and information-theoretic descriptors. The resulting quantities are rotation-curve-based diagnostics, not complete galactic energy inventories or thermodynamic entropy measures. Future studies incorporating component-separated mass models, improved uncertainty propagation, and independent galaxy properties can establish whether these descriptors capture systematic physical differences beyond the information contained in observed rotation curves.

## 6. Funding

The authors received no specific funding for this research from any funding agency in the public, commercial, or not-for-profit sectors.

## 7. Ethics, Consent to Participate, and Consent to Publish declarations

Not applicable.

## **8**. **Data Availability**

The observational rotation-curve data analysed in this study are publicly available through the SPARC database (https://astroweb.case.edu/SPARC/). The derived dataset containing the galaxy-by-galaxy dynamical, rotational-energy, radial-distribution, information-theoretic, and numerical-validation results for all 175 galaxies is provided in Supplementary Table S1. The derived data are also available from the corresponding author on reasonable request.